\documentclass[prd,onecolumn,nofootinbib]{revtex4}
\usepackage{bm,amsmath,amssymb,graphicx}

\begin{document}

\title{Schwinger's variational principle in affine theory of gravitation}
\author{Nikodem Pop{\l}awski}
\altaffiliation{NPoplawski@newhaven.edu}
\affiliation{Department of Mathematics and Physics, University of New Haven, West Haven, CT, USA}

\begin{abstract}
A Lagrangian density for the gravitational field, entirely composed from the affine connection and its derivatives, is given by the contraction of the Ricci tensor with a tensor which is inverse to the symmetric contracted square of the torsion tensor, $k_{\mu \nu}=S^{\rho}{ }_{\lambda \mu} S^{\lambda}{ }_{\rho \nu}$.
Varying the total action for the gravitational field and matter with respect to the affine connection, assuming that the matter fields are coupled to the connection only through $k_{\mu \nu}$, gives the field equations which are equivalent to the Einstein equations of general relativity with a nonzero cosmological constant if the metric tensor is defined as proportional to $k_{\mu \nu}$.
By applying Schwinger's variational principle to the corresponding action for the gravitational field, we derive the quantum commutation relations between the metric and torsion tensors in this purely affine theory.
\end{abstract}

\maketitle

{\bf 1. Affine Lagrangian}\\ \\
In the affine formulation of gravitation, the affine connection is the sole variable in the action describing the gravitational field.
The metric tensor can be defined as the derivative of the Lagrangian density with respect to the symmetrized Ricci tensor of the connection.
The Eddington Lagrangian density is given by the square root of the absolute value of the determinant of the symmetrized Ricci tensor \cite{Ed}; the stationarity of the corresponding action with respect to variations of the connection gives the Einstein equations in vacuum with a cosmological constant \cite{Sch}.

The affine formulation of gravity explains why the metric Lagrangian for the gravitational field is linear in the Riemann curvature tensor \cite{pure}.
It gives the metric field equations for the electromagnetic field, described by the Maxwell Lagrangian density, in which the metric tensor is replaced with the symmetrized Ricci tensor \cite{pureEM}.
However, adding the affine Eddington and Maxwell Lagrangians does not reproduce the metric field equations resulting from the sum of the metric Lagrangians; the affine field equations become more complicated \cite{pureEMcosmo}.
The same problem occurs for affine Lagrangians for other matter fields \cite{purematter}, and may be related to the definition of the metric tensor, which is not a purely geometrical object constructed solely from the affine connection but from the total Lagrangian density involving the matter fields.
Furthermore, the determinant and the inverse of the symmetrized Ricci tensor, which appear in these affine Lagrangians are not polynomial functions of the connection and its derivatives.

In \cite{affineNiko}, we proposed a simple Lagrangian density for the gravitational field that is solely composed from the affine connection, and is a linear function of its derivatives.
It is given by the contraction of the Ricci tensor with the inverse of the symmetric contracted square of the torsion tensor, multiplied by the determinant of this inverse tensor.
If the matter fields are coupled to the connection only through the torsion square, then the resulting field equations are equivalent to the Einstein equations of general relativity with a cosmological constant.
In this article, we apply Schwinger's variational principle to the corresponding action for the gravitational field and derive the quantum commutation relations between the metric and torsion tensors, similarly to our derivation in \cite{varNiko} for the Einstein--Cartan theory \cite{EC}.

In the affine formulation of gravitation, the affine connection $\Gamma^{\rho}_{\mu\nu}$ is the sole and fundamental variable describing the gravitational field.
Because the connection is not a tensor, it appears in the gravitational Lagrangian density only through the tensors that can be constructed from the connection.
These tensors are the curvature tensor $R^{\lambda}{ }_{\rho \mu \nu}=\Gamma_{\rho \nu, \mu}^{\lambda}-\Gamma_{\rho \mu, \nu}^{\lambda}+\Gamma^{\sigma}_{\rho \nu} \Gamma^{\lambda}_{\sigma \mu}-\Gamma^{\sigma}_{\rho \mu} \Gamma^{\lambda}_{\sigma \nu}$, where the comma denotes partial differentiation with respect to the coordinates, and the torsion tensor $S^{\rho}{ }_{\mu \nu}=\Gamma^{\rho}_{[\mu \nu]}$, where the square brackets denote antisymmetrization \cite{Car,Schou}.
A dynamical affine Lagrangian must contain derivatives of the connection, so it must contain the curvature tensor.
The simplest polynomial function of derivatives of the connection is a linear function, proportional to the curvature tensor.
One contraction of the curvature tensor gives the Ricci tensor $R_{\mu \nu}=R^{\rho}{ }_{\mu \rho \nu}$, which appears in general relativity and the Einstein--Cartan theory.
The other contraction gives the antisymmetric, segmental tensor $Q_{\mu \nu}=R^{\rho}{ }_{\rho \mu \nu}$ \cite{Schou}, which is equal to zero in these theories.
Constructing from either tensor a scalar which is linear in derivatives of the connection requires its contraction with a contravariant tensor of rank two which does not contain derivatives of the connection.
Such a tensor must therefore be a function of the torsion tensor.

Because the simplest scalar function of the torsion tensor is a quadratic function, the contracted square of the torsion tensor \cite{affineNiko}:
\begin{equation}
    k_{\mu \nu}=S^{\rho}{ }_{\lambda \mu} S^{\lambda}{ }_{\rho \nu}, \label{equ1}
\end{equation}
which is a symmetric covariant tensor of rank two, can be used to construct the gravitational Lagrangian.
The other quadratic tensors composed from torsion are $S^{\rho}{ }_{\mu \nu} S_{\rho}$ and $S_{\mu} S_{\nu}$, where $S_{\mu}=S^{\nu}{ }_{\mu \nu}$ is the torsion vector.
The tensor $k^{\mu \nu}$, which is inverse to $k_{\mu \nu}$:
\begin{equation}
    k^{\mu \rho} k_{\nu \rho}=\delta_{\nu}^{\mu}, \label{equ2}
\end{equation}
where $\delta_{\nu}^{\mu}$ is the Kronecker symbol, is a symmetric contravariant tensor of rank two.
It can be used to contract the Ricci tensor, giving a scalar $R_{\mu \nu} k^{\mu \nu}$; its contraction with the segmental tensor vanishes.
The tensor $k^{\mu \nu}$ is the only contravariant tensor whose contraction with the curvature tensor gives the affine Lagrangian which is equivalent to general relativity; $k_{\mu \nu}$ is proportional to the metric tensor.

The gravitational Lagrangian density is a scalar density, so it must contain the square root of the absolute value of the determinant of a covariant tensor of rank two \cite{Schou}, which contains the connection and no derivatives of the connection:
\begin{equation}
    k=\left|\operatorname{det}\left(k_{\mu \nu}\right)\right|.
    \label{equ3}
\end{equation}
Consequently, the the affine Lagrangian density of the gravitational field, up to a multiplicative constant, is given by \cite{affineNiko}
\begin{equation}
    \mathfrak{L}_{\mathrm{g}}=R_{\mu \nu} k^{\mu \nu} \sqrt{k}. \label{equ4}
\end{equation}
This quantity is solely composed from the affine connection, through the curvature and torsion, and is linear in derivatives of the connection.
The inverse tensor $k^{\mu \nu}$ exists only if $\operatorname{det}\left(k_{\mu \nu}\right) \neq 0$.
If spacetime is continuous, then this condition ensures that the sign of $\operatorname{det}\left(k_{\mu \nu}\right)$ is the same at all points of spacetime.\\

{\bf 2. Affine field equations}\\ \\
The field equations are obtained by varying the action for the gravitational field and matter with respect to the affine connection and equating the action variation to zero for an arbitrary variation $\delta \Gamma^{\rho}_{\mu \nu}$ \cite{Sch}.
Equivalently, they are derived by varying the Lagrangian density in the action integral, integrating by parts, applying the Gau\ss--Stokes theorem, imposing $\delta \Gamma^{\rho}_{\mu \nu}=0$ on the boundary of the integration region, and then equating to zero the coefficients of $\delta \Gamma^{\rho}_{\mu \nu}$ inside the integration region.

Without matter, the action corresponding to the Lagrangian density (\ref{equ4}) is given, up to a multiplicative constant factor, by $S=\int \mathfrak{L}_{\mathrm{g}} d \Omega$, where $d \Omega$ is an element of four-volume.
The variation of this action is
\begin{equation}
    \delta S= \int \delta R_{\mu \nu} k^{\mu \nu} \sqrt{k} d \Omega+\int\left(R_{\mu \nu}-\frac{1}{2} R_{\rho \sigma} k^{\rho \sigma} k_{\mu \nu}\right) \delta k^{\mu \nu} \sqrt{k} d \Omega,
    \label{equ5}
\end{equation}
using $\delta k=-(1/2) k k_{\mu \nu} \delta k^{\mu \nu}$ \cite{LL2}.
Using $\delta R^{\lambda}{ }_{\rho \mu \nu}=\delta \Gamma_{\rho \nu ; \mu}^{\lambda}-\delta \Gamma_{\rho \mu ; \nu}^{\lambda}-2 S^{\sigma}{ }_{\mu \nu} \delta \Gamma_{\rho \sigma}^{\lambda}$, where the semicolon denotes the covariant derivative with respect to the affine connection $\Gamma^{\rho}_{\mu \nu}$, gives $\delta R_{\mu \nu}=\delta \Gamma^{\rho}_{\mu \nu ; \rho}-\delta \Gamma^{\rho}_{\mu \rho ; \nu}-2 S^{\sigma}{ }_{\rho \nu} \delta \Gamma^{\rho}_{\mu \sigma}$ \cite{FranciscoNiko}.
The variation $\delta \Gamma^{\rho}_{\mu \nu}$ is a tensor, and $\int \mathcal{V}^{\mu}{ }_{; \mu} d \Omega=2 \int \mathcal{V}^{\mu} S_{\mu} d \Omega$ for any contravariant vector density $\mathcal{V}^{\mu}$ if hypersurface integrals on the boundary of the integration region are set to zero in variational principles \cite{Sch,Schou}.
The first term on the right side of (\ref{equ5}) therefore becomes \cite{affineNiko}
\begin{eqnarray}
    & & \int\left[2 S_{\rho} \delta \Gamma_{\mu \nu}^{\rho}-2 S_{\nu} \delta \Gamma_{\mu \rho}^{\rho}-2 S^{\sigma}{ }_{\rho \nu} \delta \Gamma_{\mu \sigma}^{\rho}\right] k^{\mu \nu} \sqrt{k} d \Omega -\int \delta \Gamma_{\mu \nu}^{\rho}(k^{\mu \nu} \sqrt{k})_{; \rho} d \Omega+\int \delta \Gamma_{\mu \rho}^{\rho}(k^{\mu \nu} \sqrt{k})_{; \nu} d \Omega \nonumber \\
    & & =\int \delta \Gamma_{\mu \nu}^{\rho}\left[2 S_{\rho} k^{\mu \nu}-2 S_{\sigma} k^{\mu \sigma} \delta_{\rho}^{\nu}-2 S^{\nu}{ }_{\rho \sigma} k^{\mu \sigma}\right] \sqrt{k} d \Omega-\int \delta \Gamma_{\mu \nu}^{\rho}(k^{\mu \nu} \sqrt{k})_{; \rho} d \Omega +\int \delta \Gamma_{\mu \nu}^{\rho} \delta_{\rho}^{\nu}(k^{\mu \sigma} \sqrt{k})_{; \sigma} d \Omega.
    \label{equ6}
\end{eqnarray}
The definitions (\ref{equ1}) and (\ref{equ2}) give
\begin{equation}
    \delta k^{\mu \nu}=-2 S^{\tau}{ }_{\kappa \sigma} k^{\rho(\mu} k^{\nu) \sigma} \delta S^{\kappa}{ }_{\tau \rho},
    \label{equ7}
\end{equation}
where round brackets denote symmetrization.
The second term on the right side of (\ref{equ5}) therefore becomes
\begin{equation}
    -\int\left(2 R_{(\alpha \beta)}-R_{\kappa \tau} k^{\kappa \tau} k_{\alpha \beta}\right) S^{\mu}{ }_{\rho \sigma} k^{\nu \alpha} k^{\beta \sigma} \delta S^{\rho}{ }_{\mu \nu} \sqrt{k} d \Omega =-\int\left(2 R_{(\alpha \beta)}-R_{\kappa \tau} k^{\kappa \tau} k_{\alpha \beta}\right) S^{[\mu}{ }_{\rho \sigma} k^{\nu] \alpha} k^{\beta \sigma} \delta \Gamma_{\mu \nu}^{\rho} \sqrt{k} d \Omega.
    \label{equ8}
\end{equation}
Consequently, the action variation (\ref{equ5}) is equal to
\begin{eqnarray}
    & & \delta S= \int\left(\left[2 S_{\rho} k^{\mu \nu}-2 S_{\sigma} k^{\mu \sigma} \delta_{\rho}^{\nu}-2 S^{\nu}{ }_{\rho \sigma} k^{\mu \sigma}\right] \sqrt{k}-(k^{\mu \nu} \sqrt{k})_{; \rho}+\delta_{\rho}^{\nu}(k^{\mu \sigma} \sqrt{k})_{; \sigma}\right. \nonumber \\
    & & \left.-\left(2 R_{(\alpha \beta)}-R_{\kappa \tau} k^{\kappa \tau} k_{\alpha \beta}\right) S^{[\mu}{ }_{\rho \sigma} k^{\nu] \alpha} k^{\beta \sigma} \sqrt{k}\right) \delta \Gamma_{\mu \nu}^{\rho} d \Omega.
    \label{equ9}
\end{eqnarray}
Equating to zero the variation (\ref{equ9}) for an arbitrary variation $\delta \Gamma^{\rho}_{\mu \nu}$ gives the field equations in vacuum \cite{affineNiko}:
\begin{equation}
    {\left[2 S_{\rho} k^{\mu \nu}-2 S_{\sigma} k^{\mu \sigma} \delta_{\rho}^{\nu}-2 S^{\nu}{ }_{\rho \sigma} k^{\mu \sigma}\right] \sqrt{k}-(k^{\mu \nu} \sqrt{k})_{; \rho}+\delta_{\rho}^{\nu}(k^{\mu \sigma} \sqrt{k})_{; \sigma}} -\left(2 R_{(\alpha \beta)}-R_{\kappa \tau} k^{\kappa \tau} k_{\alpha \beta}\right) S^{[\mu}{ }_{\rho \sigma} k^{\nu] \alpha} k^{\beta \sigma} \sqrt{k}=0.
    \label{equ10}
\end{equation}

The affine connection can be decomposed as 
\begin{equation}
    \Gamma^{\rho}_{\mu \nu}=\mathring{\Gamma}^{\rho}_{\mu \nu}+C^{\rho}{ }_{\mu \nu}, \label{equ11}
\end{equation}
where
\begin{equation}
    \mathring{\Gamma}^{\rho}_{\mu \nu}=\frac{1}{2} k^{\rho \sigma}\left(k_{\sigma \nu, \mu}+k_{\sigma \mu, \nu}-k_{\mu \nu, \sigma}\right)
    \label{equ12}
\end{equation}
are the Christoffel symbols constructed from the tensor $k_{\mu \nu}$, which form the Levi-Civita connection, and $C^{\rho}{ }_{\mu \nu}$ is a tensor.
Accordingly, $k^{\mu \nu}{ }_{; \rho}=k^{\mu \nu}{ }_{: \rho}+C^{\mu}{ }_{\sigma \rho} k^{\sigma \nu}+C^{\nu}{ }_{\sigma \rho} k^{\mu \sigma}$, where the colon denotes the covariant derivative with respect to the Christoffel symbols.
Furthermore, $k^{\mu \nu}{ }_{: \rho}=0$, $S^{\rho}{ }_{\mu \nu}=C^{\rho}{ }_{[\mu \nu]}$, and $(\sqrt{k})_{; \rho}=(\sqrt{k})_{, \rho}-$ $\Gamma^{\sigma}_{\sigma \rho} \sqrt{k}=-C^{\sigma}{ }_{\sigma \rho} \sqrt{k}$.
The field equations (\ref{equ10}) therefore become
\begin{equation}
    2 S_{\rho} k^{\mu \nu}-2 S^{\nu}{ }_{\rho \sigma} k^{\mu \sigma}-C^{\mu}{ }_{\sigma \rho} k^{\sigma \nu}-C^{\nu}{ }_{\sigma \rho} k^{\mu \sigma}+C^{\sigma}{ }_{\sigma \rho} k^{\mu \nu}+\delta_{\rho}^{\nu} C^{\mu}{ }_{\sigma \lambda} k^{\sigma \lambda} -\left(2 R_{(\alpha \beta)}-R_{\kappa \tau} k^{\kappa \tau} k_{\alpha \beta}\right) S^{[\mu}{ }_{\rho \sigma} k^{\nu] \alpha} k^{\beta \sigma}=0.
    \label{equ13}
\end{equation}
Symmetrizing (\ref{equ13}) in indices $\mu, \nu$ gives
\begin{equation}
    2 S_{\rho} k^{\mu \nu}-S^{\nu}{ }_{\rho \sigma} k^{\mu \sigma}-S^{\mu}{ }_{\rho \sigma} k^{\nu \sigma}-C^{\mu}{ }_{\sigma \rho} k^{\nu \sigma}-C^{\nu}{ }_{\sigma \rho} k^{\mu \sigma}+C^{\sigma}{ }_{\sigma \rho} k^{\mu \nu} +\frac{1}{2} \delta_{\rho}^{\nu} C^{\mu}{ }_{\sigma \lambda} k^{\sigma \lambda}+\frac{1}{2} \delta_{\rho}^{\mu} C^{\nu}{ }_{\sigma \lambda} k^{\sigma \lambda}=0,
    \label{equ14}
\end{equation}
whose solution is \cite{affineNiko}
\begin{equation}
    C^{\rho}{ }_{\mu \nu}=S^{\rho}{ }_{\mu \nu}-\frac{1}{3}\left(\delta_{\mu}^{\rho} S_{\nu}+\delta_{\nu}^{\rho} S_{\mu}\right).
    \label{equ15}
\end{equation}
The decomposition (\ref{equ11}) and the field equation (\ref{equ15}) relate the affine connection to the torsion tensor and its derivatives.

Antisymmetrizing (\ref{equ13}) in indices $\mu, \nu$ and using (\ref{equ15}) gives
\begin{equation}
    2 S^{[\mu}{ }_{\rho \sigma} k^{\nu] \sigma}+\frac{1}{3} \delta_{\rho}^{\mu} S_{\lambda} k^{\nu \lambda}-\frac{1}{3} \delta_{\rho}^{\nu} S_{\lambda} k^{\mu \lambda}-\left(2 R_{(\alpha \beta)}-R_{\kappa \tau} k^{\kappa \tau} k_{\alpha \beta}\right) S^{[\mu}{ }_{\rho \sigma} k^{\nu] \alpha} k^{\beta \sigma}=0.
    \label{equ16}
\end{equation}
This equation is satisfied if
\begin{eqnarray}
    & & S_{\mu}=0,
    \label{equ17} \\
    & & R_{(\mu \nu)}-\frac{1}{2} R_{\rho \sigma} k^{\rho \sigma} k_{\mu \nu}=k_{\mu \nu}. \label{equ18}
\end{eqnarray}
The relation (\ref{equ11}) also decomposes the curvature tensor according to $R^{\lambda}{ }_{\mu \rho \nu}=\mathring{R}^{\lambda}_{\phantom{\lambda}\mu \rho \nu}+C^{\lambda}{ }_{\mu \nu: \rho}-C^{\lambda}{ }_{\mu \rho: \nu}+C^{\lambda}{ }_{\sigma \rho} C^{\sigma}{ }_{\mu \nu}-C^{\lambda}{ }_{\sigma \nu} C^{\sigma}{ }_{\mu \rho}$, where $\mathring{R}^{\lambda}_{\phantom{\lambda}\mu \rho \nu}$ is the curvature tensor constructed from the Christoffel symbols (\ref{equ12}) instead of the affine connection \cite{Schou,FranciscoNiko}.
Because (\ref{equ15}) and (\ref{equ17}) give $C^{\rho}{ }_{\mu \nu}=S^{\rho}{ }_{\mu \nu}$, the symmetrized Ricci tensor is equal to
\begin{equation}
    R_{(\mu \nu)}=\mathring{R}_{\mu \nu}+S^{\rho}{ }_{\sigma \mu} S^{\sigma}{ }_{\rho \nu}=\mathring{R}_{\mu \nu}+k_{\mu \nu},
    \label{equ19}
\end{equation}
where $\mathring{R}_{\mu \nu}=\mathring{R}^{\rho}_{\phantom{\rho}\mu \rho \nu}$.
The field equation (\ref{equ18}) therefore becomes \cite{affineNiko}
\begin{equation}
    \mathring{R}_{\mu \nu}-\frac{1}{2} \mathring{R}_{\rho \sigma} k^{\rho \sigma} k_{\mu \nu}=2 k_{\mu \nu}.
    \label{equ20}
\end{equation}

In the presence of matter, the Lagrangian density is the sum of the Lagrangian density for the gravitational field (\ref{equ4}) and the Lagrangian density for matter $\mathfrak{L}_{\mathrm{m}}$.
The action for the gravitational field and matter is then
\begin{equation}
    S=\int\left(\mathfrak{L}_{\mathrm{g}}+\alpha \mathfrak{L}_{\mathrm{m}}\right) d \Omega,
    \label{equ21}
\end{equation}
where $\alpha$ is a constant that sets the unit of mass.
If the matter fields are not coupled to the affine connection through the covariant derivative, then they can depend on the connection only through the torsion tensor.
If the Lagrangian density for matter $\mathfrak{L}_{\mathrm{m}}$ depends on the torsion tensor only through $k_{\mu \nu}$, then the second term on the right of (\ref{equ5}) is generalized to
\begin{equation}
    \int\left(R_{\mu \nu}-\frac{1}{2} R_{\rho \sigma} k^{\rho \sigma} k_{\mu \nu}+\frac{\alpha}{\sqrt{k}} \frac{\delta \mathfrak{L}_{\mathrm{m}}}{\delta k^{\mu \nu}}\right) \delta k^{\mu \nu} \sqrt{k} d \Omega,
    \label{equ22}
\end{equation}
and the relations (\ref{equ15}) and (\ref{equ17}) remain valid.
Accordingly, the field equation (\ref{equ20}) is generalized to
\begin{equation}
    \mathring{R}_{\mu \nu}-\frac{1}{2} \mathring{R} k_{\mu \nu}=2 k_{\mu \nu}-\frac{\alpha}{\sqrt{k}} \frac{\delta \mathfrak{L}_{\mathrm{m}}}{\delta k^{\mu \nu}}.
    \label{equ23}
\end{equation}

The field equations (\ref{equ17}) and (\ref{equ23}) contain 4 equations for $S_{\mu}$ and 10 equations for $k_{\mu \nu}$, giving 14 equations for the 24 components of the torsion tensor.
If the matter fields depend on the torsion tensor only through $k_{\mu \nu}$, then 10 components of $S^{\rho}{ }_{\mu \nu}$ are undetermined.
At least 10 components of the torsion tensor propagate because the equations for $k_{\mu \nu}$ are second-order differential equations.\\

{\bf 3. Metric and equivalency to general relativity with cosmological constant}\\ \\
The field equations (\ref{equ20}) has the form of the Einstein equations of general relativity in vacuum with a nonzero cosmological constant if we define the metric tensor $g_{\mu \nu}$ as proportional to $k_{\mu \nu}$ \cite{affineNiko}:
\begin{equation}
    g_{\mu \nu}=\frac{2}{\Lambda} k_{\mu \nu},
    \label{equ24}
\end{equation}
where $\Lambda$ is an arbitrary constant with the dimension of inverse square length.
Accordingly, the Christoffel symbols and the curvature and Ricci tensor constructed from $k_{\mu \nu}$ are equal to those constructed from $g_{\mu \nu}$.
The field equations (\ref{equ20}) therefore become equivalent to the Einstein equations with the cosmological constant:
\begin{equation}
    R_{\mu \nu}-\frac{1}{2} R g_{\mu \nu}=\Lambda g_{\mu \nu}. \label{equ25}
\end{equation}
The relation (\ref{equ24}) gives the cosmological constant the physical meaning: this constant provides the length scale of the affine connection relative to the metric tensor.
It also naturally derives the cosmological constant as an intrinsic property of spacetime.

The definition of the metric tensor (\ref{equ24}) gives the square of the interval, $d s^{2}=$ $g_{\mu \nu} d x^{\mu} d x^{\nu}$, in terms of the torsion tensor: $d s^{2}=(2/\Lambda) S^{\rho}{ }_{\lambda \mu} d x^{\mu} S^{\lambda}{ }_{\rho \nu} d x^{\nu}=D^{\rho}{ }_{\lambda} D^{\lambda}{ }_{\rho}=\operatorname{tr}\left(D^{2}\right)$, where the matrix $D$ is defined as $D^{\rho}{ }_{\lambda}=\left(2/\Lambda\right)^{1 / 2} S^{\rho}{ }_{\lambda \mu} d x^{\mu}$.
The definition (\ref{equ24}) describes physical spacetime if
\begin{equation}
    \operatorname{det}\left(k_{\mu \nu}\right)<0
    \label{equ26}
\end{equation}
is satisfied at all points of spacetime.
This condition, which constrains the torsion tensor, ensures that the metric tensor has the Lorentzian signature and can therefore be reduced at any point by a coordinate transformation to the Minkowski tensor of flat spacetime.

In the presence of matter fields, which depend on the connection only through the tensor $k_{\mu \nu}$, and thus the torsion tensor, substituting (\ref{equ24}) into (\ref{equ23}) and using the definition of the metric energy--momentum tensor of matter $T_{\mu \nu}$ \cite{LL2,FranciscoNiko}: $\delta \mathfrak{L}_{\mathrm{m}}=(1/2) T_{\mu \nu} \sqrt{-g} \delta g^{\mu \nu}$, where $g=\operatorname{det}\left(g_{\mu \nu}\right)$, gives
\begin{equation}
    R_{\mu \nu}-\frac{1}{2} R g_{\mu \nu}=\Lambda g_{\mu \nu}-\frac{\alpha}{\Lambda} T_{\mu \nu}.
    \label{equ27}
\end{equation}
The contracted Bianchi identity applied to the left side of (\ref{equ27}) gives the conservation law for the energy and momentum of matter.
This equation is equivalent to the Einstein equations with the gravitational constant
\begin{equation}
    G=-\frac{\alpha c^{4}}{8 \pi \Lambda}.
    \label{equ28}
\end{equation}

In the presence of matter fields, which are coupled to the affine connection through the covariant derivative, such as Dirac spinors, (\ref{equ15}) and (\ref{equ23}) are modified by terms depending on these fields.
To describe fermionic matter, the metric tensor must be defined using (\ref{equ1}) and (\ref{equ24}) satisfying the condition (\ref{equ26}).
Subsequently, the Lorentz group can be constructed and spinors can be defined \cite{FranciscoNiko}.
Including Dirac spinors, which are coupled to the affine connection not only through $k_{\mu \nu}$ but also through the covariant derivative with the Fock--Ivanenko coefficients, may result in the field equations that are equivalent or similar to the Einstein--Cartan field equations of the Einstein--Cartan--Sciama--Kibble theory of gravity \cite{EC,FranciscoNiko} with a cosmological constant.
In this theory, the gravitational Lagrangian density is proportional to the curvature scalar as in general relativity, and the total action for the gravitational field and matter is varied with respect to two independent variables: metric and torsion.
Regarding torsion as a variable naturally includes the spin angular momentum of matter in the field equations and conservation laws, linearly relating the torsion tensor to the spin density of fermions \cite{EC,FranciscoNiko}.
The coupling between fermions and torsion is significant only at extremely high densities that exist in the very early universe and in black holes; even in neutron stars the predictions of the Einstein--Cartan theory are indistinguishable from those of general relativity.

In the Einstein--Cartan theory, torsion generates a negative correction from the spin-torsion coupling to the energy density, which acts like gravitational repulsion, which may prevent the formation of gravitational singularities in black holes and at the beginning of the Universe \cite{reg}.
Consequently, the collapsing matter in a black hole would avoid a singularity and instead reach a nonsingular bounce, after which it would expand as a new, closed universe on the other side of its event horizon \cite{cosmo}, providing a theoretical explanation for black hole cosmology, according to which our Universe might have originated as a baby universe in a parent black hole existing in another universe \cite{Pat}.
This avoidance is also valid for nonspherical collapse \cite{shear}.
Enormous particle pair production in strong nonstationary gravitational fields can naturally generate a finite period of exponential expansion: inflation \cite{infl}.
Moreover, torsion imposes a spatial extension on fermions \cite{non} and removes the ultraviolet divergence of radiative corrections represented by Feynman diagrams with closed loops \cite{torsional}.
We expect that the affine theory of gravitation with spinor fields also avoids gravitational singularities and infinities in quantum electrodynamics.\\

{\bf 4. Quantum commutation relations}\\ \\
The affine formulation of gravity is similar to gauge theories of the other fundamental forces.
In the presence of the gravitational field, the partial derivative is generalized to the coordinate-covariant derivative by introducing the affine connection, whereas in the presence of the electromagnetic field, it is generalized to the gauge-covariant derivative by introducing the electromagnetic potential.
The connection is the dynamical variable in the affine theory of gravitation, like the electromagnetic potential in classical electrodynamics.
It is possible to construct a classical theory of gravity and electromagnetism, in which the torsion vector acts like the electromagnetic potential \cite{em}.

The field equations of a classical theory are obtained in Hamilton's principle of stationary action by varying the action with respect to every variable $\phi$ and equating the corresponding action variation to zero for every variation $\delta\phi$.
In a quantum theory, Hamilton's principle is generalized to Schwinger's variational principle, according to which the variation of the transition amplitude between an initial state $|\alpha_i\rangle$ and a final state $|\alpha_f\rangle$ is equal to the matrix element connecting the two states of the variation $\delta S$ of the action integral operator $S$, multiplied by $i/\hbar$ \cite{Schwi,var}:
\begin{equation}
    \delta\langle\alpha_f|\alpha_i\rangle=\frac{i}{\hbar}\langle\alpha_f|\delta S|\alpha_i\rangle.
    \label{equ29}
\end{equation}
If Schwinger's principle is applied to variations that vanish on the boundary of the integration domain, then the left side of (\ref{equ29}) is equal to zero.
Because the states $|\alpha_i\rangle$ and $|\alpha_f\rangle$ are arbitrary, the operator $\delta S$ vanishes, giving the operator form of Hamilton's principle.
If Schwinger's principle is applied to variations that vanish only for the initial state, the variation in the Schr\"{o}dinger picture applies a unitary operator $U=1+(i/\hbar)\delta S$ to the adjoint final state, which is equivalent to applying the Hermitian conjugate $U^\dagger$ to the final state, $|\alpha_f\rangle\rightarrow U^\dagger|\alpha_f\rangle$.
In the Heisenberg picture, this variation applies to any operator $O$ acting on the final state a unitary transformation $O\rightarrow UOU^{-1}=O-(i/\hbar)[O,\delta S]$, where the square brackets denote the commutator.
Schwinger's variational principle is therefore equivalent to \cite{Schwi,var}
\begin{equation}
    \delta O=-\frac{i}{\hbar}[O,\delta S].
    \label{equ30}
\end{equation}

For a particle in quantum mechanics, the coordinate operator $q_i$ can be taken as $O$.
The action as a function of the coordinates and time at the final state, $\delta S=\delta\int Ldt=\sum p_j\delta q_j-H\delta t$, where $L$ is the Lagrangian, $p_j=\partial L/\partial\dot{q}_j$ is the generalized momentum corresponding to a generalized coordinate $q_j$, and $H=\sum p_j\dot{q}_j-L$ is the Hamiltonian \cite{var,LL1}.
The term $\delta S$ is the variation of the action at the boundary of the integration region: at the final time.
For a variation in which only the coordinates $q_i$ are changed, $\delta S=\sum p_j\delta q_j$ and Schwinger's principle (\ref{equ30}) gives $\delta q_i=-(i/\hbar)[q_i,\sum p_j\delta q_j]$, which is satisfied if $[q_i,q_j]=0$ and $[q_i,p_j]=i\hbar\delta_{ij}$.
By adding to the action $S$ the quantity $-\sum p_j q_j$, its variation becomes $\delta S=-\sum q_j\delta p_j$.
Schwinger's principle (\ref{equ30}) gives then $\delta p_i=(i/\hbar)[p_i,\sum q_j\delta p_j]$, which is satisfied if $[p_i,p_j]=0$ and $[p_i,q_j]=-i\hbar\delta_{ij}$.
Schwinger's principle therefore gives the canonical commutation relations of quantum mechanics \cite{Schwi,var}.

For the gravitational field in the Einstein--Cartan theory of gravity, the metricity condition $g_{\mu\nu;\rho}=0$ gives (\ref{equ11}), in which $\mathring{\Gamma}^{\rho}_{\mu \nu}$ are the Christoffel symbols (\ref{equ12}) constructed from the metric tensor and $C^\rho_{\phantom{\rho}\mu\nu}=S^\rho_{\phantom{\rho}\mu\nu}+2S_{(\mu\nu)}^{\phantom{(\mu\nu)}\rho}$ is the contortion tensor.
The Lagrangian density for the gravitational field in the Einstein--Cartan theory of gravity is the same as in the general theory of relativity: $\mathfrak{L}_{\mathrm{g}}=-(1/2\kappa)R_{\mu\nu}g^{\mu\nu}\sqrt{-g}$, where $\kappa=8\pi G/c^4$.
The Einstein--Cartan action is thus given by \cite{varNiko,FranciscoNiko}
\begin{eqnarray}
    & & S=-\frac{1}{2\kappa c}\int R_{\mu\nu}g^{\mu\nu}\sqrt{-g}d\Omega=-\frac{1}{2\kappa c}\int g^{\mu\nu}(\mathring{R}_{\mu \nu}-2C^\rho_{\phantom{\rho}\mu\rho:\nu}-C^\rho_{\phantom{\rho}\mu\rho}C^\sigma_{\phantom{\sigma}\nu\sigma}+C^\rho_{\phantom{\rho}\mu\sigma}C^\sigma_{\phantom{\sigma}\nu\rho})\sqrt{-g}d\Omega \nonumber \\
    & & =-\frac{1}{2\kappa c}\int g^{\mu\nu}(\mathring{R}_{\mu \nu}-C^\rho_{\phantom{\rho}\mu\rho}C^\sigma_{\phantom{\sigma}\nu\sigma}+C^\rho_{\phantom{\rho}\mu\sigma}C^\sigma_{\phantom{\sigma}\nu\rho})\sqrt{-g}d\Omega+\frac{1}{\kappa c}\int(g^{\mu\nu}C^\rho_{\phantom{\rho}\mu\rho}\sqrt{-g})_{,\nu}d\Omega.
    \label{equ31}
\end{eqnarray}
The last term in (\ref{equ31}) can be written as a hypersurface integral: $(2/\kappa c)\int\mathfrak{g}^{\mu\nu}S_\mu df_\nu$, where $\mathfrak{g}^{\mu\nu}=\sqrt{-g}g^{\mu\nu}$ is the contravariant metric tensor density and $df_\mu$ is an element of the closed hypersurface surrounding the integration four-volume; for a volume hypersurface $df_\mu=\delta^0_\mu dV$, where $dV$ is an element of the volume.
The boundary term in the variation of the action with respect to the torsion tensor is
\begin{equation}
    \delta S=\frac{2}{\kappa c}\int\mathfrak{g}^{\mu\nu}\delta S_\mu df_\nu=\frac{2}{\kappa c}\int\mathfrak{g}^{\mu 0}\delta S_\mu dV.
    \label{equ32}
\end{equation}
Putting this variation into Schwinger's principle (\ref{equ30}) for $O=S_\mu$ gives
\begin{equation}
    \delta S_\mu({\bf x},t)=-\frac{2i}{\hbar\kappa c}\left[S_\mu({\bf x},t),\int(\mathfrak{g}^{\nu 0}\delta S_\nu)({\bf x}',t)dV'\right],
    \label{equ33}
\end{equation}
which is satisfied if
\begin{equation}
    [S_\mu({\bf x},t),S_\nu({\bf x}',t)]=0,\quad [S_\mu({\bf x},t),\mathfrak{g}^{\nu 0}({\bf x}',t)]=\frac{i}{2}\hbar\kappa c\delta^\nu_\mu{\bm\delta}({\bf x}-{\bf x}')=4\pi il^2_\textrm{P}\delta^\nu_\mu{\bm\delta}({\bf x}-{\bf x}'),
    \label{equ34}
\end{equation}
where $l_\textrm{P}$ is the Planck length.
The equal-time commutation relations (\ref{equ34}) are covariant under general coordinate transformations $x^\mu\to x'^\nu(x^\mu)$.

For the affine theory of gravity \cite{affineNiko}, the variation of the action with respect to the affine connection (\ref{equ9}) is
\begin{eqnarray}
    & & \delta S= \int\left(\left[2 S_{\rho} k^{\mu \nu}-2 S_{\sigma} k^{\mu \sigma} \delta_{\rho}^{\nu}-2 S^{\nu}{ }_{\rho \sigma} k^{\mu \sigma}\right] \sqrt{k}-(k^{\mu \nu} \sqrt{k})_{; \rho}+\delta_{\rho}^{\nu}(k^{\mu \sigma} \sqrt{k})_{; \sigma}\right. \nonumber \\
    & & \left.-\left(2 R_{\alpha \beta}-R_{\kappa \tau} k^{\kappa \tau} k_{\alpha \beta}\right) S^{[\mu}{ }_{\rho \sigma} k^{\nu] (\alpha} k^{\beta) \sigma} \sqrt{k}\right) \delta \Gamma_{\mu \nu}^{\rho} d \Omega.
    \label{equ35}
\end{eqnarray}
The boundary term in (\ref{equ35}) is
\begin{eqnarray}
    & & \int\Bigl(-(k^{\mu \nu} \sqrt{k}\delta \Gamma_{\mu \nu}^{\rho})_{, \rho}+(\delta_{\rho}^{\nu}k^{\mu \sigma} \sqrt{k}\delta \Gamma_{\mu \nu}^{\rho})_{, \sigma}-\bigl(2 \Gamma_{\alpha \beta}^{\lambda}S^{[\mu}{ }_{\rho \sigma} k^{\nu] (\alpha} k^{\beta) \sigma} \sqrt{k} \delta \Gamma_{\mu \nu}^{\rho}\bigr)_{,\lambda}+\bigl(2 \Gamma_{\alpha \lambda}^{\lambda}S^{[\mu}{ }_{\rho \sigma} k^{\nu] (\alpha} k^{\beta) \sigma} \sqrt{k} \delta \Gamma_{\mu \nu}^{\rho}\bigr)_{,\beta} \nonumber \\
    & & +\bigl(\Gamma_{\kappa \tau}^{\lambda}k^{\kappa \tau} k_{\alpha \beta}S^{[\mu}{ }_{\rho \sigma} k^{\nu] (\alpha} k^{\beta) \sigma} \sqrt{k} \delta \Gamma_{\mu \nu}^{\rho}\bigr)_{,\lambda}-\bigl(\Gamma_{\kappa \lambda}^{\lambda}k^{\kappa \tau} k_{\alpha \beta}S^{[\mu}{ }_{\rho \sigma} k^{\nu] (\alpha} k^{\beta) \sigma} \sqrt{k} \delta \Gamma_{\mu \nu}^{\rho}\bigr)_{,\tau}\Bigr) d \Omega,
    \label{equ36}
\end{eqnarray}
and can be written as a hypersurface integral:
\begin{eqnarray}
    & & \int\Bigl(-k^{\mu \nu} \sqrt{k}\delta \Gamma_{\mu \nu}^{\rho}df_{\rho}+\delta_{\rho}^{\nu}k^{\mu \sigma} \sqrt{k}\delta \Gamma_{\mu \nu}^{\rho}df_{\sigma}-2 \Gamma_{\alpha \beta}^{\lambda}S^{[\mu}{ }_{\rho \sigma} k^{\nu] (\alpha} k^{\beta) \sigma} \sqrt{k} \delta \Gamma_{\mu \nu}^{\rho}df_{\lambda}+2 \Gamma_{\alpha \lambda}^{\lambda}S^{[\mu}{ }_{\rho \sigma} k^{\nu] (\alpha} k^{\beta) \sigma} \sqrt{k} \delta \Gamma_{\mu \nu}^{\rho}df_{\beta} \nonumber \\
    & & +\Gamma_{\kappa \tau}^{\lambda}k^{\kappa \tau} k_{\alpha \beta}S^{[\mu}{ }_{\rho \sigma} k^{\nu] (\alpha} k^{\beta) \sigma} \sqrt{k} \delta \Gamma_{\mu \nu}^{\rho}df_{\lambda}-\Gamma_{\kappa \lambda}^{\lambda}k^{\kappa \tau} k_{\alpha \beta}S^{[\mu}{ }_{\rho \sigma} k^{\nu] (\alpha} k^{\beta) \sigma} \sqrt{k} \delta \Gamma_{\mu \nu}^{\rho}df_{\tau}\Bigr).
    \label{equ37}
\end{eqnarray}
For a volume hypersurface, it becomes a volume integral:
\begin{eqnarray}
    & & \int\Bigl(-\delta^{0}_{\rho}k^{\mu \nu} \sqrt{k}+\delta_{\rho}^{\nu}k^{\mu 0} \sqrt{k}-2 \Gamma_{\alpha \beta}^{0}S^{[\mu}{ }_{\rho \sigma} k^{\nu] (\alpha} k^{\beta) \sigma} \sqrt{k}+2 \Gamma_{\alpha \lambda}^{\lambda}S^{[\mu}{ }_{\rho \sigma} k^{\nu] (\alpha} k^{0) \sigma} \sqrt{k} \nonumber \\
    & & +\Gamma_{\kappa \tau}^{0}k^{\kappa \tau} k_{\alpha \beta}S^{[\mu}{ }_{\rho \sigma} k^{\nu] (\alpha} k^{\beta) \sigma} \sqrt{k}-\Gamma_{\kappa \lambda}^{\lambda}k^{\kappa 0} k_{\alpha \beta}S^{[\mu}{ }_{\rho \sigma} k^{\nu] (\alpha} k^{\beta) \sigma} \sqrt{k}\Bigr)\delta \Gamma_{\mu \nu}^{\rho}dV=\int\mathfrak{I}^{\mu \nu}{ }_{\rho}\delta \Gamma_{\mu \nu}^{\rho}dV,
    \label{equ38}
\end{eqnarray}
where $\mathfrak{I}^{\mu \nu}{ }_{\rho}$ is the quantity in the round brackets in (\ref{equ38}).
This quantity must be multiplied by $-1/2\kappa c$ for the correct dimension.
Putting this variation into Schwinger's principle (\ref{equ30}) for $O=\Gamma_{k l}^{i}$ gives
\begin{equation}
    \delta \Gamma_{k l}^{i}({\bf x},t)=\frac{i}{2\hbar\kappa c}\left[\Gamma_{k l}^{i}({\bf x},t),\int(\mathfrak{I}^{\mu \nu}{ }_{\rho}\delta \Gamma_{\mu \nu}^{\rho})({\bf x}',t)dV'\right],
    \label{equ39}
\end{equation}
which is satisfied if
\begin{equation}
    [\Gamma_{k l}^{i}({\bf x},t),\mathfrak{I}^{\mu \nu}{ }_{\rho}({\bf x}',t)]=-2i\hbar\kappa c\delta^{i}_{\rho}\delta^{\mu}_{k}\delta^{\nu}_{l}{\bm\delta}({\bf x}-{\bf x}')=-16\pi il^2_\textrm{P}\delta^{i}_{\rho}\delta^{\mu}_{k}\delta^{\nu}_{l}{\bm\delta}({\bf x}-{\bf x}').
    \label{equ40}
\end{equation}
These relations are the equal-time commutation relations for the affine theory of gravitation.
They give the quantum commutation relations between the metric and
torsion tensors.

I am grateful to Francisco Guedes and my Parents, Bo\.{z}enna Pop{\l}awska and Janusz Pop{\l}awski, for supporting this work.


\begin{thebibliography}{}
\bibitem{Ed} A. S. Eddington, {\em The Mathematical Theory of Relativity} (Cambridge University Press, 1924).
\bibitem{Sch} E. Schr\"{o}dinger, Proc. R. Irish Acad. A {\bf 51}, 163 (1948); Proc. R. Irish Acad. A {\bf 51}, 205 (1948); Proc. R. Irish Acad. A {\bf 52}, 1 (1948); {\em Space-Time Structure} (Cambridge University Press, 1954).
\bibitem{pure} J. Kijowski, Gen. Relativ. Gravit. {\bf 9}, 857 (1978); M. Ferraris and J. Kijowski, Gen. Relativ. Gravit. {\bf 14}, 37 (1982); Gen. Relativ. Gravit. {\bf 14}, 165 (1982); A. Jakubiec and J. Kijowski, J. Math. Phys. {\bf 30}, 1073 (1989); J. Math. Phys. {\bf 30}, 1077 (1989); N. J. Pop{\l}awski, Int. J. Mod. Phys. A {\bf 23}, 1891 (2008).
\bibitem{pureEM} M. Ferraris and J. Kijowski, Lett. Math. Phys. {\bf 5}, 127 (1981); N. J. Pop{\l}awski, Int. J. Mod. Phys. A {\bf 23}, 567 (2008).
\bibitem{pureEMcosmo} M. Ferraris and J. Kijowski, {\em Proceedings of Conference on Differential Geometry and Its Applications}, ed. O. Kowalski, p. 167 (Univerzita Karlova, 1982); N. J. Pop{\l}awski, Int. J. Mod. Phys. D {\bf 18}, 809 (2009); Found. Phys. {\bf 39}, 307 (2009).
\bibitem{purematter} J. Kijowski, B. Pawlik, and W. M. Tulczyjew, Bull. Acad. Polon. Sci. {\bf 27}, 163 (1979); J. Kijowski and G. Magli, Class. Quantum Grav. {\bf 15}, 3891 (1998).
\bibitem{affineNiko} N. Pop{\l}awski, Gen. Relativ. Gravit. {\bf 46}, 1625 (2014).
\bibitem{varNiko} N. Pop{\l}awski, Phys. Rev. D {\bf 89}, 027501 (2014); Phys. Rev. D {\bf 114}, 129907 (2026).
\bibitem{EC} D. W. Sciama, Proc. Cambridge Phil. Soc. {\bf 54}, 72 (1958); T. W. B. Kibble, J. Math. Phys. {\bf 2}, 212 (1961); D. W. Sciama, {\em Recent Developments in General Relativity}, p. 415 (Pergamon, 1962); Rev. Mod. Phys. {\bf 36}, 463 (1964); Rev. Mod. Phys. {\bf 36}, 1103 (1964); F. W. Hehl and B. K. Datta, J. Math. Phys. {\bf 12}, 1334 (1971); F. W. Hehl, Phys. Lett. A {\bf 36}, 225 (1971); Gen. Relativ. Gravit. {\bf 4}, 333 (1973); F. W. Hehl, Gen. Relativ. Gravit. {\bf 5}, 491 (1974); E. A. Lord, {\em Tensors, Relativity and Cosmology} (McGraw-Hill, 1976); F. W. Hehl, P. von der Heyde, G. D. Kerlick, and J. M. Nester, Rev. Mod. Phys. {\bf 48}, 393 (1976); V. de Sabbata and M. Gasperini, {\it Introduction to Gravitation} (World Scientific, 1985); V. de Sabbata and C. Sivaram, {\it Spin and Torsion in Gravitation} (World Scientific, 1994); I. L. Shapiro, Phys. Rep. {\bf 357}, 113 (2002); R. T. Hammond, Rep. Prog. Phys. {\bf 65}, 599 (2002).
\bibitem{Car} \'{E}. Cartan, C. R. Acad. Sci. {\bf 174}, 593 (1922).
\bibitem{Schou} J. A. Schouten, {\em Ricci Calculus} (Springer, 1954).
\bibitem{LL2} L. D. Landau and E. M. Lifshitz, {\em The Classical Theory of Fields} (Pergamon, 1975).
\bibitem{FranciscoNiko} N. Pop{\l}awski, {\em Classical Physics: Spacetime and Fields}, arXiv:0911.0334 (2024);\\F. R. B. Guedes and N. J. Pop{\l}awski, Class. Quantum Grav. {\bf 41}, 065011 (2024).
\bibitem{reg} W. Kopczy\'{n}ski, Phys. Lett. A {\bf 39}, 219 (1972); Phys. Lett. A {\bf 43}, 63 (1973); A. Trautman, Nat. Phys. Sci. {\bf 242}, 7 (1973); J. Tafel, Phys. Lett. A {\bf 45}, 341 (1973); F. W. Hehl, P. von der Heyde, and G. D. Kerlick, Phys. Rev. D {\bf 10}, 1066 (1974); B. Kuchowicz, Astrophys. Space Sci. {\bf 39}, 157 (1976); Astrophys. Space Sci. {\bf 40}, 167 (1976); Gen. Relativ. Gravit. {\bf 9}, 511 (1978).
\bibitem{cosmo} N. J. Pop{\l}awski, Phys. Lett. B {\bf 694}, 181 (2010); Phys. Lett. B {\bf 701}, 672 (2011); Gen. Relativ. Gravit. {\bf 44}, 1007 (2012); N. Pop{\l}awski, Phys. Rev. D {\bf 85}, 107502 (2012); J. L. Cubero and N. J. Pop{\l}awski, Class. Quantum Grav. {\bf 37}, 025011 (2020).
\bibitem{Pat} I. D. Novikov, J. Exp. Theor. Phys. Lett. {\bf 3}, 142 (1966); R. K. Pathria, Nature {\bf 240}, 298 (1972); V. P. Frolov, M. A. Markov, and V. F. Mukhanov, Phys. Lett. B {\bf 216}, 272 (1989); Phys. Rev. D {\bf 41}, 383 (1990); L. Smolin, Class. Quantum Grav. {\bf 9}, 173 (1992); W. M. Stuckey, Am. J. Phys. {\bf 62}, 788 (1994); D. A. Easson and R. H. Brandenberger, J. High Energy Phys. {\bf 06}, 024 (2001); N. J. Pop{\l}awski, Phys. Lett. B {\bf 687}, 110 (2010).
\bibitem{shear} N. Pop{\l}awski, Zh. Eksp. Teor. Fiz. {\bf 159}, 448 (2021); J. Exp. Theor. Phys. {\bf 132}, 374 (2021); Int. J. Mod. Phys. A {\bf 40}, 2544007 (2025).
\bibitem{infl} N. Pop{\l}awski, Astrophys. J. {\bf 832}, 96 (2016); G. Unger and N. Pop{\l}awski, Astrophys. J. {\bf 870}, 78 (2019).
\bibitem{non} N. J. Pop{\l}awski, Phys. Lett. B {\bf 690}, 73 (2010); Phys. Lett. B {\bf 727}, 575 (2013).
\bibitem{torsional} N. Pop{\l}awski, Found. Phys. {\bf 50}, 900 (2020); M. Del Grosso and N. Pop{\l}awski, Class. Quantum Grav. {\bf 41}, 225001 (2024).
\bibitem{em} K. Borchsenius, Gen. Relativ. Gravit. {\bf 7}, 527 (1976); R. T. Hammond, Class. Quantum Grav. {\bf 6}, L195 (1989); N. J. Pop{\l}awski, Int. J. Theor. Phys. {\bf 49}, 1481 (2010).
\bibitem{Schwi} J. Schwinger, Phys. Rev. {\bf 82}, 914 (1951); Phys. Rev. {\bf 91}, 713 (1953).
\bibitem{var} W. Yourgrau and S. Mandelstam, {\em Variational Principles in Dynamics and Quantum Theory} (Dover, 1979).
\bibitem{LL1} L. D. Landau and E. M. Lifshitz, {\it Mechanics} (Pergamon, 1976).
\end{thebibliography}
\end{document}